\documentclass{iopconfser}
\usepackage{graphicx}
\usepackage{hyperref}
\usepackage{url}
\usepackage{color}
\usepackage{multirow}
\usepackage{makecell}
\usepackage{float}
\usepackage{wrapfig}
\usepackage{subcaption}

\hypersetup{colorlinks=true,citecolor=blue,urlcolor=black,linkcolor=blue}
 
\begin{document}

\graphicspath{{figures/}}

\title{The ePIC Longitudinally-segmented Forward Hadronic Calorimeter (LFHCal)}

\author{Emily Pottebaum$^{1}$}

\affil{$^1$Physics Department, Yale University, New Haven, USA}

\email{emily.pottebaum@yale.edu}

\begin{abstract}
The Longitudinally-segmented Forward Hadronic Calorimeter \\(LFHCal) is a sampling hadronic calorimeter which will cover the forward (hadron-going) region in the ePIC detector at the Electron-Ion Collider (EIC). The physics goals of the EIC demand strong jet reconstruction performance in this region to investigate small momentum-fraction phenomena. To achieve this, the LFHCal is constructed from alternating layers of steel plate and 5$\times$5 SiPM-on-scintillator tiles, enabling fine segmentation in both the transverse and longitudinal directions. Prototype LFHCal modules have been tested at the CERN PS and SPS beamlines using HGCROC ASICs to digitize the signals. We discuss the design, engineering, and module production plans along with test beam campaign details in these proceedings.
\end{abstract}

\section{Introduction}
\label{intro}
In February 2026, after nearly 26 years of operation, the Relativistic Heavy Ion Collider (RHIC) shut down for the final time. The close of the RHIC era makes way for the Electron-Ion Collider (EIC), which will take advantage of the existing infrastructure to collide, as the name suggests, electrons with protons and heavier ions. The EIC science program is guided by a range of questions, including: How do the mass and spin of nucleons arise from quarks and gluons? How are quarks and gluons distributed in space and momentum in the nucleon and in nuclei? How does hadronic confinement emerge from color-charged partons? Where does gluon saturation set in?

\begin{wrapfigure}[17]{l}[0pt]{0.59\textwidth}
    \centering
\includegraphics[width=0.58\textwidth]{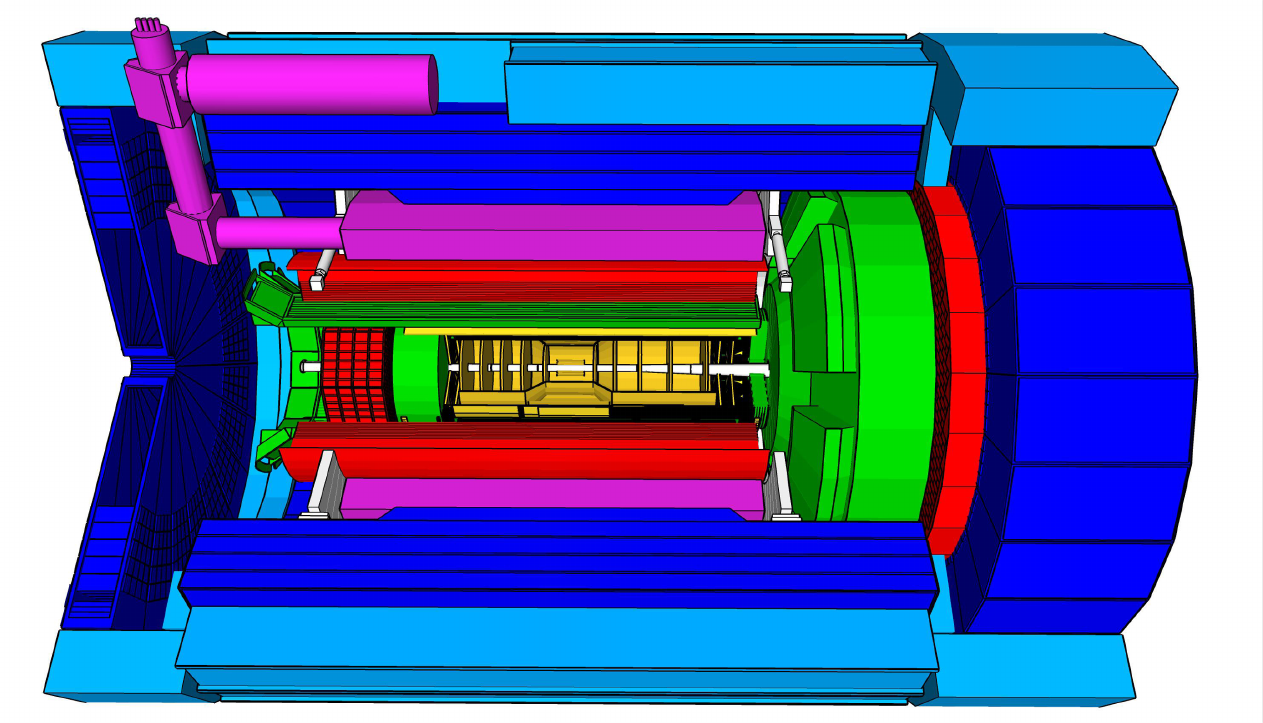}
    \caption{The central ePIC detector. Pictured are the hadronic calorimeters (dark blue), electromagnetic calorimeters (red), particle identification detectors (green), tracking detectors (yellow), and the solenoid magnet (pink).}
    \label{epic-detector}
\end{wrapfigure}

In order to investigate these questions, the full-scope performance goals of the EIC include high collision luminosity ($\mathcal{L}$ = 10\textsuperscript{33}-10\textsuperscript{34}\, cm\textsuperscript{-2}s\textsuperscript{-1}); highly polarized ($P \sim$ 70\%) electron, proton, and light ion beams; ion beams ranging from deuterons to uranium nuclei; and a large center-of-mass energy range ($\sim$20 - 140\,GeV) \cite{eic_whitePaper, eic_yellowPaper}.

The Electron-Proton/Ion Collider (ePIC) is the planned general purpose detector for the EIC and includes 26 subsystems over $\pm$ 40\,m. The central detector, pictured in Fig.~\ref{epic-detector}, covers $|\eta| < 4$ in pseudorapidity. 

\section{Design of the LFHCal}
\label{design}
Located at $1.2 <\eta < 4$ in the forward (hadron-going) region of the ePIC central detector, the Longitudinally-segmented Forward Hadronic Calorimeter (LFHCal) is designed for precision measurement and shower containment of high energy particles in a dense hadronic environment. This is particularly important for jet reconstruction as tracking performance falls off at high rapidity. The LFHCal therefore requires excellent energy resolution for hadrons ($\sigma(E) \sim 50\%/\sqrt{E} \oplus 10\%$ when combined with the forward electromagnetic calorimeter), adequate transverse granularity that accounts for local particle abundance, and sufficient longitudinal granularity to identify showers starting at different depths.

\begin{figure}[h]
\centering
\includegraphics[width=\textwidth,clip]{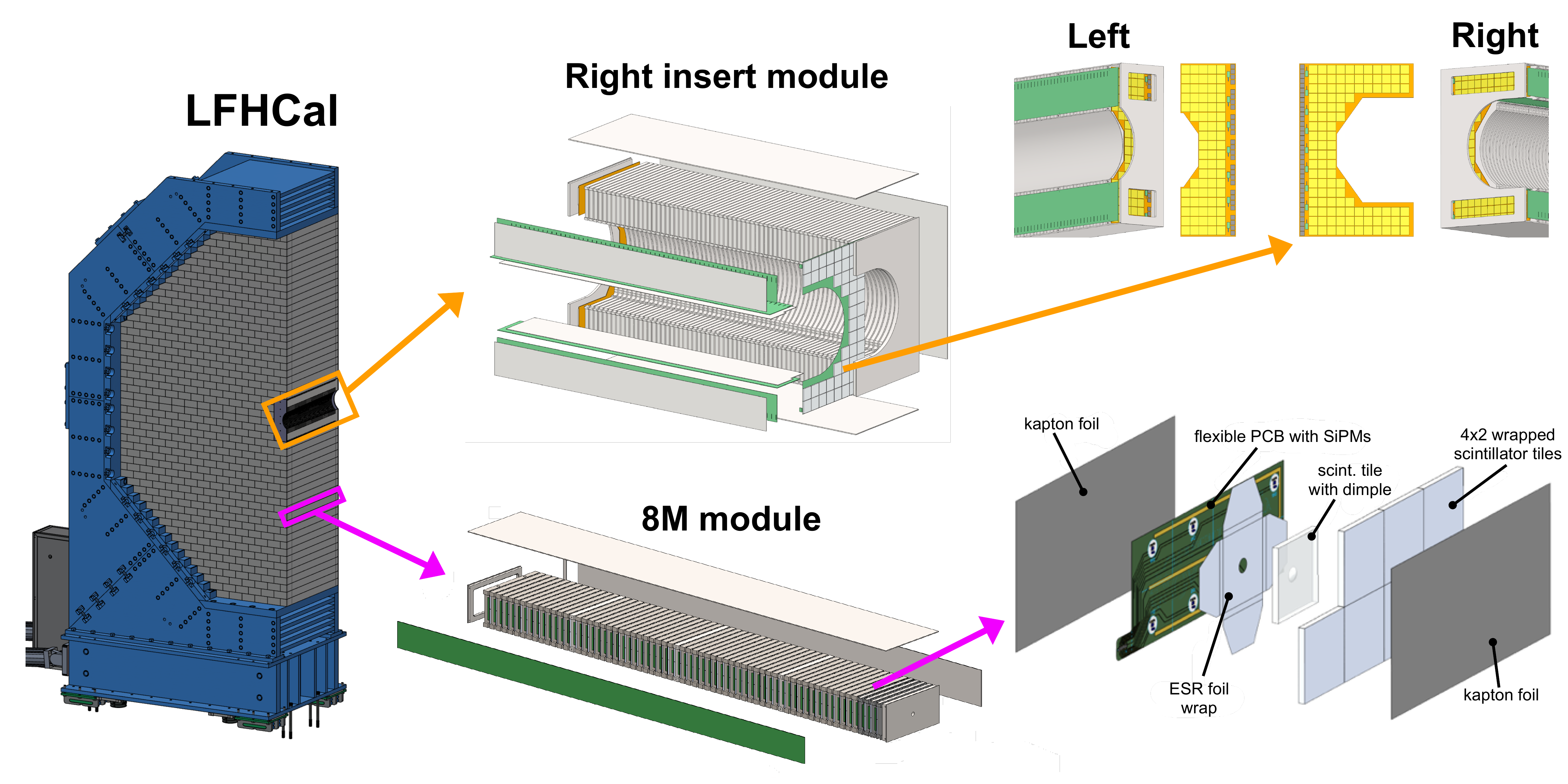}
\caption{A diagram of the LFHCal showing the insert module along the top and an 8M module along the bottom. Individual scintillator layers for each are shown in greater detail on the right.}
\label{lfhcal-exploded}       
\end{figure}

The LFHCal has a longitudinally alternating steel and scintillator SiPM-on-tile design inspired by the CALICE AHCal \cite{calice-ahcal}. There are two primary components: a high granularity insert built from two halves surrounding the beam pipe, and the main LFHCal built from mostly ``8M'' modules (with half-transverse-sized ``4M'' modules to fill in gaps in the geometry). The LFHCal will use a CALOROC readout, a version of the H2GCROC ASIC developed for the CMS HGCAL \cite{hgcroc} modified to have a streaming (self-triggered) readout.

The insert module is responsible for distinguishing shower maxima close to the beam pipe. It consists of 60 layers of steel interleaved with layers of several $5\times5$ cm$^2$ machine cut scintillator tiles. The insert modules will be removable during long shutdown periods for annealing/replacement of the SiPMs and tiles should it be needed.

Most of the volume of the LFHCal consists of 8M modules, which are 10\,$\times$\,20\,$\times$\,132 cm$^3$ laser-welded steel absorber structures with 60 interleaved layers of 4\,$\times$\,2 scintillator tile assemblies, each tile having a transverse area of 5$\times$5 cm$^2$. The majority of the modules will be equipped with a total of 470,000 injection molded tiles. Modules within a one meter radius of the beam pipe where the necessity of radiation hardness is most significant will be equipped with a total of 58,000 machine cut tiles, which have a higher light yield (see Section \ref{tileqa}). Each layer has a flexible PCB that contains the SiPMs and connects to a long PCB that runs along one side of the module. This board transfers signal to the CALOROC readout PCB located on the back of the module.

\begin{wrapfigure}[25]{l}[0pt]{0.5\textwidth}
    \centering
    \includegraphics[width=0.48\textwidth]{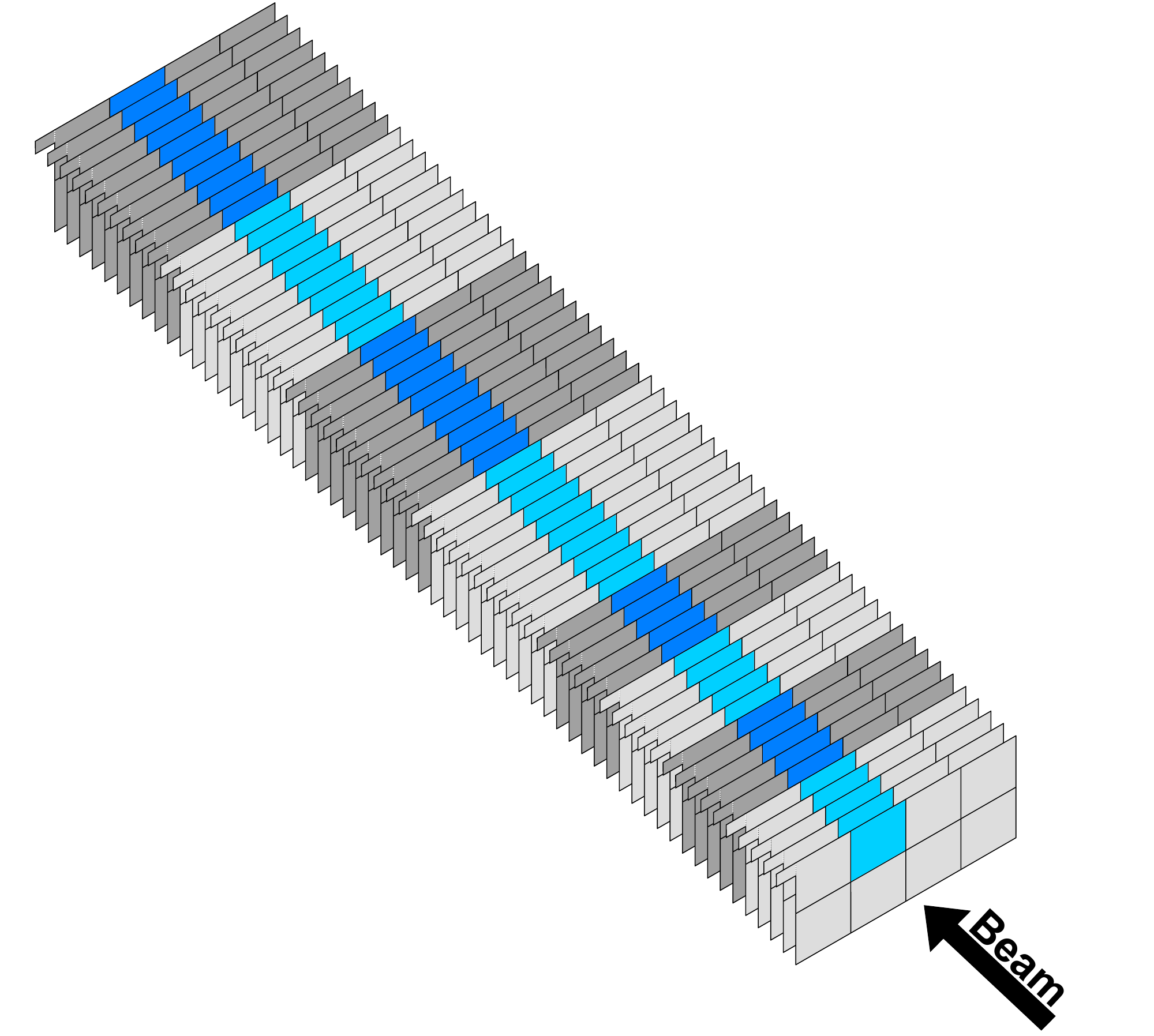}
    \caption{An illustration of the 60 scintillator layers in an 8M module. The highlighted blue tiles indicate a single tower, and the alternating light and dark gray sections indicate summed longitudinal segments. This summing scheme, with four sets of five summed layers followed by four sets of ten summed layers, is one scheme that was tested during the 2026 SPS test beam campaign (see Section \ref{TB}).}
    \label{8m-tower}
\end{wrapfigure}

Each 8M module consists of eight longitudinal towers, as depicted by the tiles highlighted in blue in Fig.~\ref{8m-tower}. Sets of five or ten consecutive tiles in a tower are summed together, resulting in eight segments per tower (with eight readout channels, one for each tower, per segment).

\section{Quality assurance}
\label{QA}
Several institutions have been involved in quality assurance testing for the LFHCal. Here we focus on contributions from Yale University.
\subsection{Scintillator testing}
\label{tileqa}
We have two dedicated test bench setups for scintillating tile QA at Yale: one for measuring tile dimensions and another for light yield studies. The custom automated optical scan setup is capable of photographing 200 tiles per hour. The image processing software measures the height and width of each tile after applying a pixel-to-millimeter calibration and rotation correction. Measurements of 4.76\,$\times$\,4.81 cm$^2$ prototype tiles of a given type (machined or injection molded) are consistent within 100 $\mu$m.

\begin{wrapfigure}[18]{l}[0pt]{0.5\textwidth}
    \centering
\includegraphics[width=0.48\textwidth]{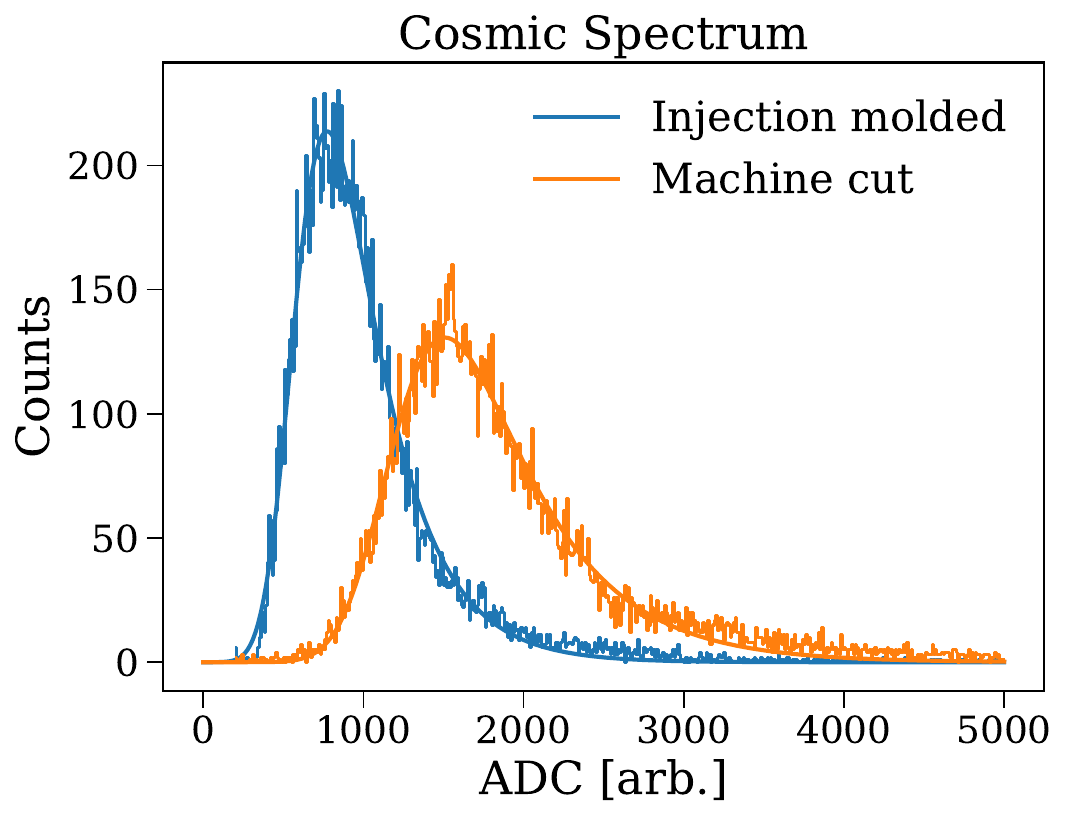}
    \caption{The cosmic ray muon energy spectrum (in units of ADC counts) of an injection molded polystyrene tile (blue) and a machine cut EJ-200 tile (orange), indicating a greater light yield from the latter.}
    \label{LYplot}
\end{wrapfigure}

Light yield studies are performed using both cosmic muons and a $^{90}$Sr source, with different tile geometries and production mechanisms tested. The tile being measured is placed in between two vertically stacked coincidence-triggered tiles. We find the light yield is higher in the machine cut tiles, made from EJ-200 plastic scintillator \cite{EJ200}, than in the injected molded tiles, made from polystyrene 665. This agrees with other light yield studies of machined EJ-200 tiles and injection molded polystyrene tiles \cite{scintLY}.

\subsection{SiPM testing}
\label{sipmqa}
The LFHCal will use over 500,000 Hamamatsu S14160-1315PS MPPCs, most of which are $1.3 \times 1.3$ mm$^2$ (machined tiles, used in the region nearest to the beam pipe, will use $3 \times 3$ mm$^2$ SiPMs for radiation hardness) and have a 15 $\mu$m pixel pitch \cite{sipms}. To ensure performance quality and consistency, 5\% of the SiPMs to be used in the LFHCal were randomly selected for a representative sample. The quality assurance campaign at Yale measures the physical and operational characteristics of each SiPM in this sample. A microscope is used to check for and photograph any surface defects, such as scratches and bubbles in the epoxy. Operational parameters, including the breakdown voltage $V_{BD}$ and dark current $I_D$, are measured with an automated characterization setup developed by collaborators from the University of Debrecen. 

\begin{figure}[h]
\centering
\includegraphics[width=\textwidth,clip]{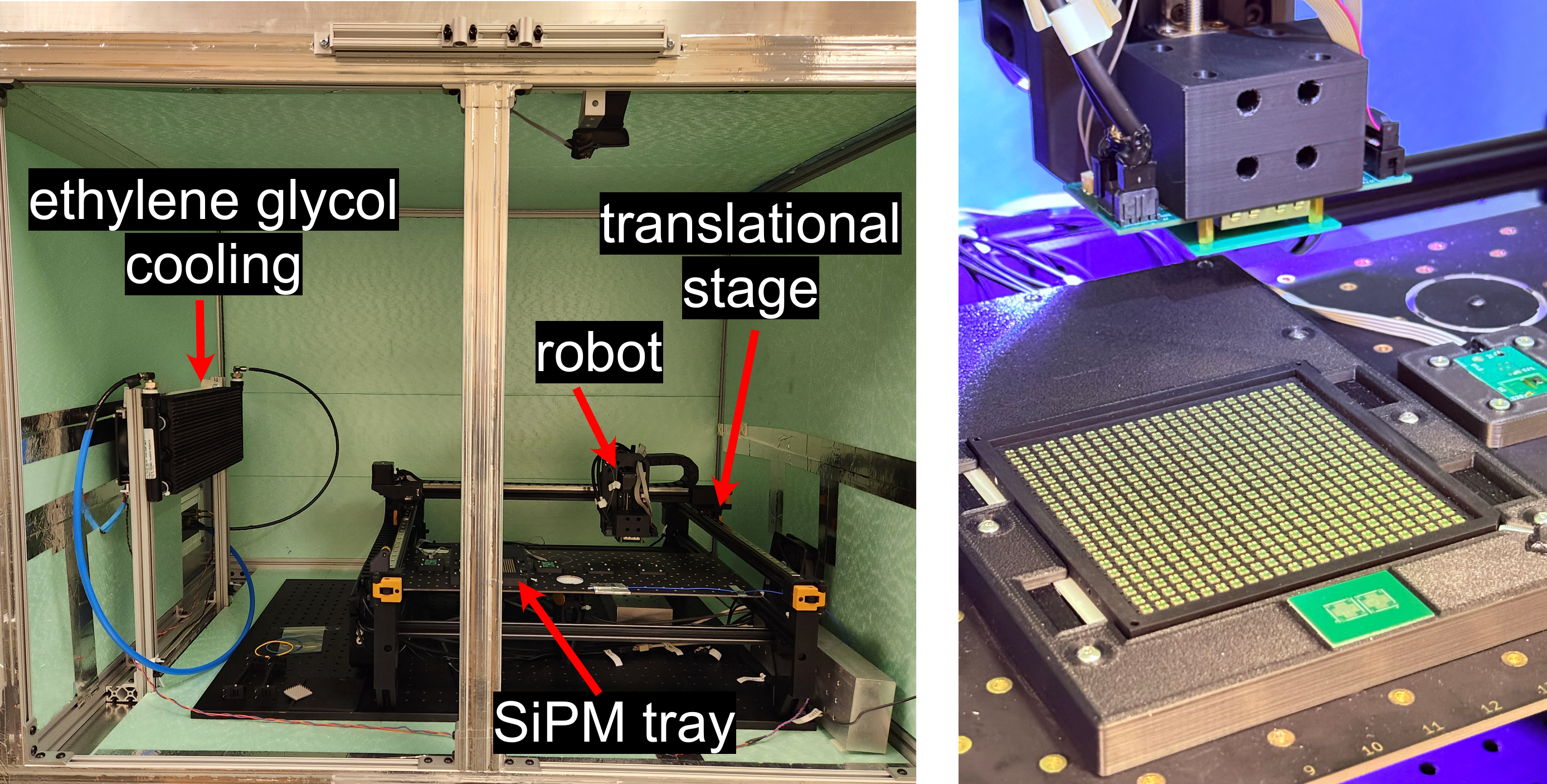}
\caption{The automated SiPM QA test stand dark box (left) and robot probe head with SiPMs to be tested (right). This setup was designed by collaborators from the University of Debrecen.}
\label{sipmteststand}       
\end{figure}

The current setup is capable of measuring 460 SiPMs (one tray) in one day. The SiPMs are placed inside the dark box, which is held at a set temperature via ethylene glycol convection cooling, and illuminated by diffused light from an LED pulser. For each SiPM, the single photon spectrum (SPS) and current versus voltage curve (IV) are measured and corresponding $V_{BD}$ values are extracted. $V_{BD}^{IV}$ corresponds to the turn-on (ramp-up) breakdown voltage, and $V_{BD}^{SPS}$ to the turn-off (ramp-down) value. The LED pulser is then turned off so that $I_D$ may be measured at both the manufacturer-recommended operating voltage $V_{op} = V_{BD}^{IV} + 4 V$ and at a bias below the breakdown voltage $V_{bias} = V_{BD}^{IV} - 3 V$. For sake of efficiency, the value of $V_{BD}$ extracted from the IV measurement, which is much quicker than the SPS measurement, is used. A paper detailing the development and results from the SiPM QA campaign will be available in early 2027.

\section{Test beams}
\label{TB}
Six test beam campaigns were undertaken between 2023 and 2026 at CERN's Proton Synchrotron (PS) and Super Proton Synchrotron (SPS) beamlines. The number of test beams allowed for validation of different prototype components over a broad range of beam energies and species. A brief summary of each is given in Table \ref{TBtable}.

The 2023 test beams used simplified setups with relatively few layers to facilitate studies of cross-talk, light leakage, and absorber materials. This allowed for validation of the wrapping material and procedure as well as the optimization of the per-layer flexible PCB design. In 2024 an initial 64-layer 8M module design was tested using both the well-understood CAEN DT5202 frontend \cite{dt5202} (also used for SiPM readout in the 2023 campaigns) and the H2GCROC ASICs. Results from the 2024 campaign motivated firmware upgrades for improved chip synchronization and data transfer going forward.

\begin{wrapfigure}[44]{l}{0.6\textwidth}
    \includegraphics[width=0.58\textwidth]{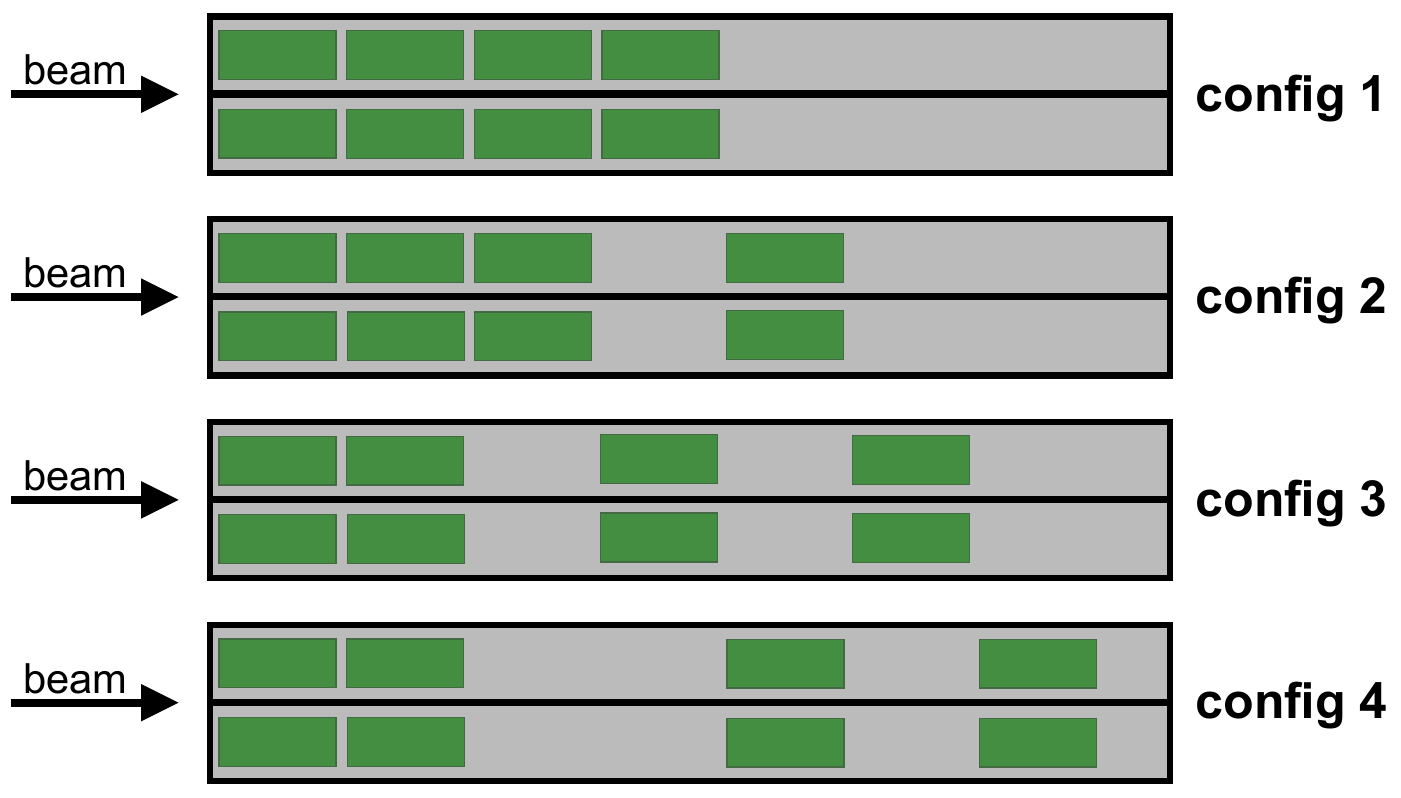}
    \caption{In the 2025 test beam campaign, hadron beam data was taken with four different configurations of the setup as shown here. The two 8M modules are shown for every configuration, where each green rectangle is a group of eight scintillator layers. Combined analysis of data taken in each configuration allows one to get a composite image of two (near) fully populated modules.}
    \label{tb2025-configs}
    \smallskip\par
    \includegraphics[width=.58\textwidth]{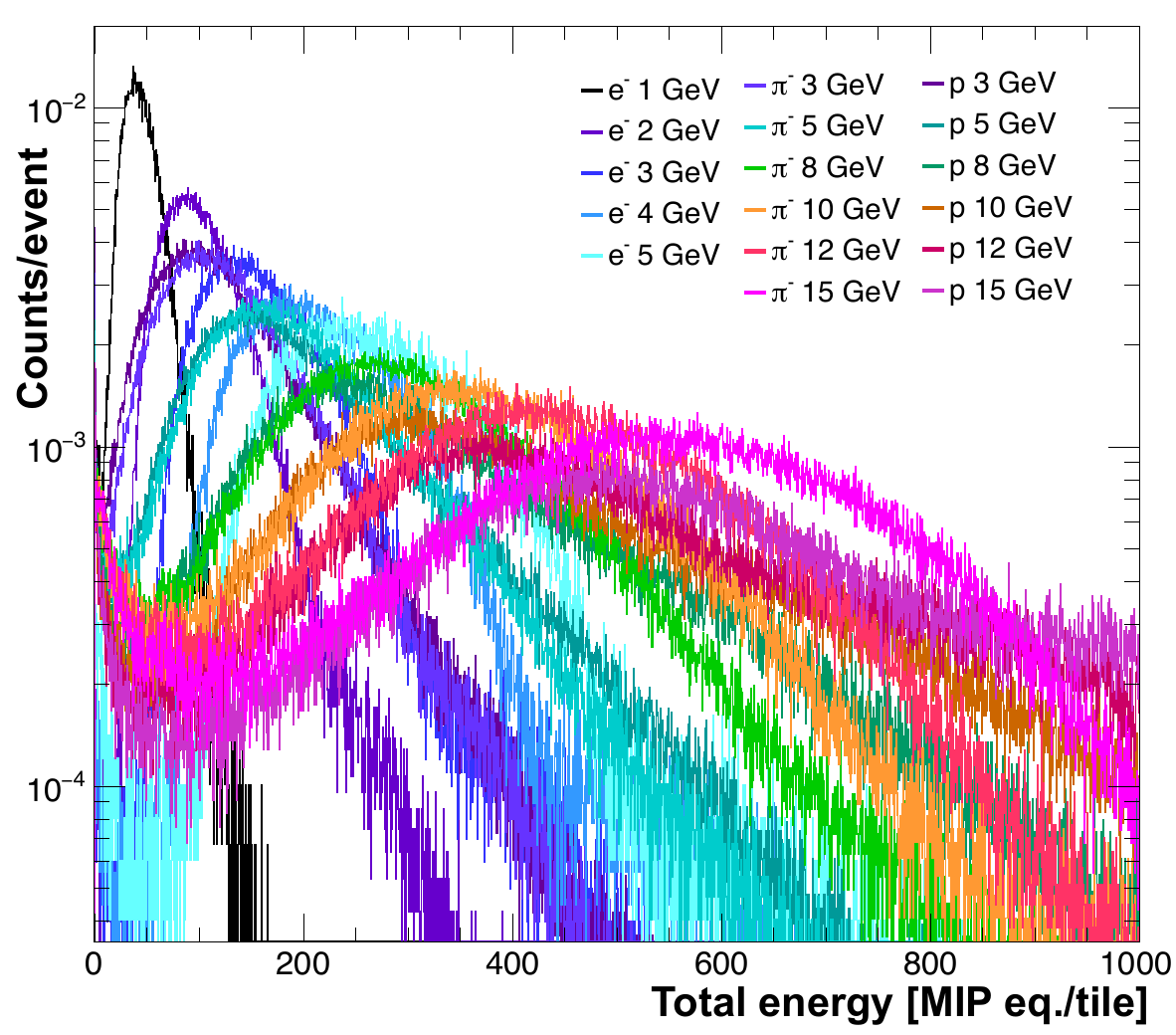}
    \caption{Energy spectra from the 2025 test beam campaign, in units of minimally-ionizing particle (MIP) energy per scintillating tile. 5 GeV muon beams were used to perform energy calibration. Shown are data from electron, negative hadron ($\pi^-$), and positive hadron ($p$) PS beams over a range of beam energies. Note that no particle selection cuts to remove contamination from other species have been made on the data shown.}
    \label{tb2025-spec}     
\end{wrapfigure}

An updated 60-layer 8M module design using an electron-beam welded steel structure was first tested in the 2025 campaign at the PS beamline. Two module prototypes, each half filled with 32 scintillator layers, were stacked on top of each other. For longitudinal shower development, hadron runs were taken with the four different layer configurations depicted in Fig.~\ref{tb2025-configs}. The primary physics goals from the 2025 test beam, longitudinal shower profiles and an estimation of the electron energy resolution, are ongoing analysis projects. We plan to show these results in the coming months.

The final two test beam campaigns took place in 2026, both using fully populated 60-layer 8M modules. The first, located at the PS beamline, used two modules stacked on top of each other. These modules were fully populated and incorporated the first full scale signal transfer PCBs which extend the longitudinal length of a given module. The second test beam campaign, conducted at the SPS beamline, used six fully populated 8M modules stacked in two columns and three rows. Data was taken using two variations on the signal summing PCB design, each with four sets of five summed layers and four sets of ten summed layers for a total of eight longitudinal segments. In addition to tests of the summing PCBs, the six module setup enables more comprehensive shower containment studies than is possible with only two modules.

\begin{center}
\begin{table}[h]
\caption{A summary of the six LFHCal test beam campaigns undergone between 2023 and 2026.}
\begin{tabular}{|c|c|c|c|}
    \hline
    \textbf{Year} & \textbf{Location} & \textbf{Setup} & \textbf{Readout} \\
    \hline
    \multirow{2}*{\textbf{2023}} & CERN SPS H4 & 8 scintillator layers & \multirow{2}*{CAEN DT5202} \\
    \cline{2-3}
    & CERN PS T09 & 4 tungsten layers, 10 layers steel + scintillator &  \\
    \hline
    \hline
    \multirow{2}*{\textbf{2024}} & \multirow{2}*{CERN PS T09} & \multirow{2}*{8M module ($\times 1$), 64 scintillator layers} & 
    CAEN DT5202 \\
    \cline{4-4}
    & & & H2GCROC \\
    \hline
    \hline
    \textbf{2025} & CERN PS T09 & 8M modules ($2\times1$), 32 scint. layers each & H2GCROC \\
    \hline
    \hline
    \multirow{2}*{\textbf{2026}} & CERN PS T10 & 8M modules ($2\times1$), 60 scint. layers each & \multirow{2}*{H2GCROC} \\
    \cline{2-3}
    & CERN SPS H2 & 8M modules ($3\times2$), 60 scint. layers, summing PCBs & \\
    \hline
\end{tabular}
\label{TBtable}
\end{table}
\end{center}

\section{Outlook}
Development of ePIC detector subsystems is well underway, and the LFHCal is no exception. With the module design largely finalized and thousands of SiPMs having undergone quality assurance testing, module production will ramp up in 2027. Results from the test beam data analysis, including energy resolution estimations and shower profile measurements, are expected to be reported in the coming months. 

E.P. acknowledges funding by the Office of Nuclear Physics of the U.S. Department of Energy under Award No. DE-SC0004168. The entire LFHCal team thanks CERN for providing the test beam facilities and beam time at the PS and SPS beamlines. We are grateful to the CERN accelerator, beamline, and experimental area operations teams, as well as the technical, safety, and survey support staff, for their assistance throughout the beam tests.

\bibliographystyle{iopbibstyle}
\bibliography{references}

\end{document}